\documentclass[11pt,a4paper]{article}
\usepackage[T1]{fontenc}
\usepackage{lmodern}
\usepackage[margin=28.5mm,top=26mm,bottom=27mm,footskip=14mm]{geometry}
\usepackage{amsmath,amssymb,amsthm,mathtools,booktabs,microtype}
\usepackage[round,authoryear]{natbib}
\usepackage{tikz}
\usepackage[font=small,labelfont=bf]{caption}
\usepackage[bookmarksnumbered]{hyperref}
\definecolor{navy}{RGB}{24,54,94}
\definecolor{rust}{RGB}{154,63,23}
\hypersetup{colorlinks=true,linkcolor=navy,citecolor=navy,urlcolor=navy,
 pdftitle={When Does More Capital Make an Insurer Less Safe?},pdfauthor={Zijun Meng},
 pdfsubject={Insurance demand, investment and solvency regulation},
 pdfkeywords={Insurance, limited liability, solvency, aggregate risk}}
\setcitestyle{aysep={,},citesep={,}}
\newtheoremstyle{result}{9pt plus 2pt}{7pt plus 2pt}{\normalfont}{}%
  {\bfseries}{.}{.55em}{\thmname{#1}\thmnumber{ #2}\thmnote{ \textnormal{(#3)}}}
\theoremstyle{result}
\newtheorem{theorem}{Theorem}
\newtheorem{lemma}{Lemma}
\newtheorem{proposition}{Proposition}
\newtheorem{corollary}{Corollary}
\newcommand{\E}{\mathbb E}
\newcommand{\Prob}{\mathbb P}
\newcommand{\ind}{\mathbf 1}

\newcommand{\doi}[1]{\href{https://doi.org/#1}{\nolinkurl{#1}}}
\begin{document}
\setlength{\abovedisplayskip}{8pt plus 2pt minus 2pt}
\setlength{\belowdisplayskip}{8pt plus 2pt minus 2pt}
\begin{center}
{\LARGE\bfseries When Does More Capital\\[2pt]Make an Insurer Less Safe?\par}
\vspace{1.1em}
{\large Zijun Meng\par}
\vspace{0.35em}
{\large 26 December 2026\par}
\end{center}
\begin{abstract}
An insurer that receives more capital may go from paying every
promised claim to defaulting as often as regulation allows. When can we
rule out an intermediate choice without knowing buyers' preferences? Buyers choose coverage and pay a fixed multiple of what
they expect to collect. As default becomes more likely, they may buy
larger promises, but premium revenue always falls. We use this
distinction to characterize when the switch is direct for all
risk-averse populations with a tie at positive capital before the
budget binds. In particular, if premiums at the limit exceed promises,
some buyers can make an intermediate portfolio more profitable. Near the switch, tightening the limit can restore certain payment
at arbitrarily small cost to shareholders. A small common loss can
bring the switch forward even when each buyer's loss distribution
stays the same.
\end{abstract}

\section{Introduction}

Consider an insurer required to pay its claims with probability at
least 96 percent. It currently pays with certainty. After receiving a
small capital injection, it changes its portfolio and the probability
of payment falls to 96 percent. Why would an insurer take so much
more risk when it could choose any payment probability in between?

\begin{figure}[!t]
\centering
\begin{tikzpicture}[font=\footnotesize,line join=round,line cap=round]
\begin{scope}[x=1.34cm,y=.53cm]
 \node[anchor=south] at (2,3.6) {\small (a) Gain to shareholders};
 \foreach \y in {-4,-2,0,2}{
    \draw[black!16] (0,\y)--(4,\y);
    \node[left] at (0,\y) {$\y$};}
 \draw[black!65] (0,3.4)--(0,-4.6)--(4,-4.6);
 \draw[black!47] (0,0)--(4,0);
 \foreach \x in {0,1,2,3,4}{
    \draw[black!65] (\x,-4.6)--++(0,-.09);
    \node[below] at (\x,-4.68) {$\x$};}
 \node[anchor=north] at (2,-5.61) {Default probability (\%)};
 \draw[rust,thick,densely dashed] plot coordinates {
        (0.00000,0.00000) (0.10000,-0.20582) (0.20000,-0.39576) (0.30000,-0.57004) 
        (0.40000,-0.72889) (0.50000,-0.87249) (0.60000,-1.00104) (0.70000,-1.11470) 
        (0.80000,-1.21365) (0.90000,-1.29804) (1.00000,-1.36800) (1.10000,-1.42367) 
        (1.20000,-1.46518) (1.30000,-1.49263) (1.40000,-1.50614) (1.50000,-1.50579) 
        (1.60000,-1.49169) (1.70000,-1.46392) (1.80000,-1.42256) (1.90000,-1.36767) 
        (2.00000,-1.29933) (2.10000,-1.21759) (2.20000,-1.12251) (2.30000,-1.01413) 
        (2.40000,-0.89251) (2.50000,-0.75767) (2.60000,-0.60967) (2.70000,-0.44851) 
        (2.80000,-0.27424) (2.90000,-0.08687) (3.00000,0.11358) (3.10000,0.32709) 
        (3.20000,0.55367) (3.30000,0.79329) (3.40000,1.04597) (3.50000,1.31169) 
        (3.60000,1.59048) (3.70000,1.88232) (3.80000,2.18724) (3.90000,2.50525) 
        (4.00000,2.83636)};
 \draw[navy,very thick] plot coordinates {
        (0.00000,0.00000) (0.10000,-0.26606) (0.20000,-0.51673) (0.30000,-0.75222) 
        (0.40000,-0.97277) (0.50000,-1.17858) (0.60000,-1.36983) (0.70000,-1.54672) 
        (0.80000,-1.70939) (0.90000,-1.85802) (1.00000,-1.99274) (1.10000,-2.11371) 
        (1.20000,-2.22103) (1.30000,-2.31484) (1.40000,-2.39524) (1.50000,-2.46234) 
        (1.60000,-2.51623) (1.70000,-2.55701) (1.80000,-2.58476) (1.90000,-2.59955) 
        (2.00000,-2.60146) (2.10000,-2.59054) (2.20000,-2.56687) (2.30000,-2.53050) 
        (2.40000,-2.48147) (2.50000,-2.41984) (2.60000,-2.34563) (2.70000,-2.25889) 
        (2.80000,-2.15966) (2.90000,-2.04795) (3.00000,-1.92378) (3.10000,-1.78719) 
        (3.20000,-1.63819) (3.30000,-1.47678) (3.40000,-1.30298) (3.50000,-1.11680) 
        (3.60000,-0.91822) (3.70000,-0.70726) (3.80000,-0.48391) (3.90000,-0.24816) 
        (4.00000,0.00000)};
 \draw[black!85,thick,dash pattern=on 0pt off 2pt] plot coordinates {
        (0.00000,0.00000) (0.10000,-0.32630) (0.20000,-0.63769) (0.30000,-0.93440) 
        (0.40000,-1.21666) (0.50000,-1.48467) (0.60000,-1.73863) (0.70000,-1.97873) 
        (0.80000,-2.20513) (0.90000,-2.41800) (1.00000,-2.61749) (1.10000,-2.80374) 
        (1.20000,-2.97688) (1.30000,-3.13704) (1.40000,-3.28434) (1.50000,-3.41888) 
        (1.60000,-3.54077) (1.70000,-3.65010) (1.80000,-3.74696) (1.90000,-3.83142) 
        (2.00000,-3.90358) (2.10000,-3.96350) (2.20000,-4.01124) (2.30000,-4.04687) 
        (2.40000,-4.07044) (2.50000,-4.08200) (2.60000,-4.08160) (2.70000,-4.06928) 
        (2.80000,-4.04507) (2.90000,-4.00902) (3.00000,-3.96115) (3.10000,-3.90148) 
        (3.20000,-3.83005) (3.30000,-3.74686) (3.40000,-3.65194) (3.50000,-3.54529) 
        (3.60000,-3.42692) (3.70000,-3.29685) (3.80000,-3.15506) (3.90000,-3.00157) 
        (4.00000,-2.83636)};
 \node[right,rust] at (4,2.836) {$0.604$};
 \node[right,navy] at (4,0) {$0.564$};
 \node[right] at (4,-2.836) {$0.524$};
\end{scope}
\begin{scope}[shift={(8.0cm,-2.438cm)},x=.605cm,y=.96cm]
 \node[anchor=south] at (5,4.53) {\small (b) Optimal default probability (\%)};
 \foreach \y in {0,1,2,3,4}{
    \draw[black!16] (0,\y)--(10,\y);
    \node[left] at (0,\y) {$\y$};}
 \draw[black!65] (0,4.4167)--(0,0)--(10,0);
 \foreach \x in {2,6,8,10}{
    \draw[black!65] (\x,0)--++(0,-.05);
    \node[below] at (\x,-.045) {$\x$};}
 \draw[black!55,densely dotted] (.564103,0)--(.564103,4);
 \draw[black!45,densely dashed] (4.125,0)--(4.125,4);
 \node[below] at (.564103,-.045) {$0.564$};
 \node[below] at (4.125,-.045) {$4.125$};
 \node[anchor=north] at (5,-.558) {Capital per buyer};
 \draw[navy,very thick] (0,0)--(.564103,0);
 \draw[navy,very thick] (.564103,4)--(4.125,4) plot coordinates {
        (4.12500,4.00000) (4.25000,3.90449) (4.37500,3.81357) (4.50000,3.72692) 
        (4.62500,3.64423) (4.75000,3.56522) (4.87500,3.48966) (5.00000,3.41732) 
        (5.12500,3.34800) (5.25000,3.28150) (5.37500,3.21765) (5.50000,3.15630) 
        (5.62500,3.09730) (5.75000,3.04051) (5.87500,2.98581) (6.00000,2.93308) 
        (6.12500,2.88222) (6.25000,2.83313) (6.37500,2.78572) (6.50000,2.73990) 
        (6.62500,2.69559) (6.75000,2.65272) (6.87500,2.61121) (7.00000,2.57100) 
        (7.12500,2.53204) (7.25000,2.49425) (7.37500,2.45760) (7.50000,2.42202) 
        (7.62500,2.38748) (7.75000,2.35392) (7.87500,2.32131) (8.00000,2.28960) 
        (8.12500,2.25876) (8.25000,2.22875) (8.37500,2.19954) (8.50000,2.17109) 
        (8.62500,2.14338) (8.75000,2.11638) (8.87500,2.09005) (9.00000,2.06439) 
        (9.12500,2.03935) (9.25000,2.01492) (9.37500,1.99107) (9.50000,1.96779) 
        (9.62500,1.94506) (9.75000,1.92285) (9.87500,1.90114) (10.00000,1.87993)};
 \fill[navy] (.564103,0) circle (1.6pt) (.564103,4) circle (1.6pt);
\end{scope}
\end{tikzpicture}
\caption{Why the insurer skips intermediate portfolios. In (a) each
curve gives the change in expected equity from accepting default
instead of paying with certainty, in thousandths of the mean loss.
Labels give capital per buyer. In (b) both dots are optimal at the
switch. The decline begins when all funds are invested in the risky
asset. Section~\ref{sec:example} gives the parameters.}\label{fig:switch}
\end{figure}
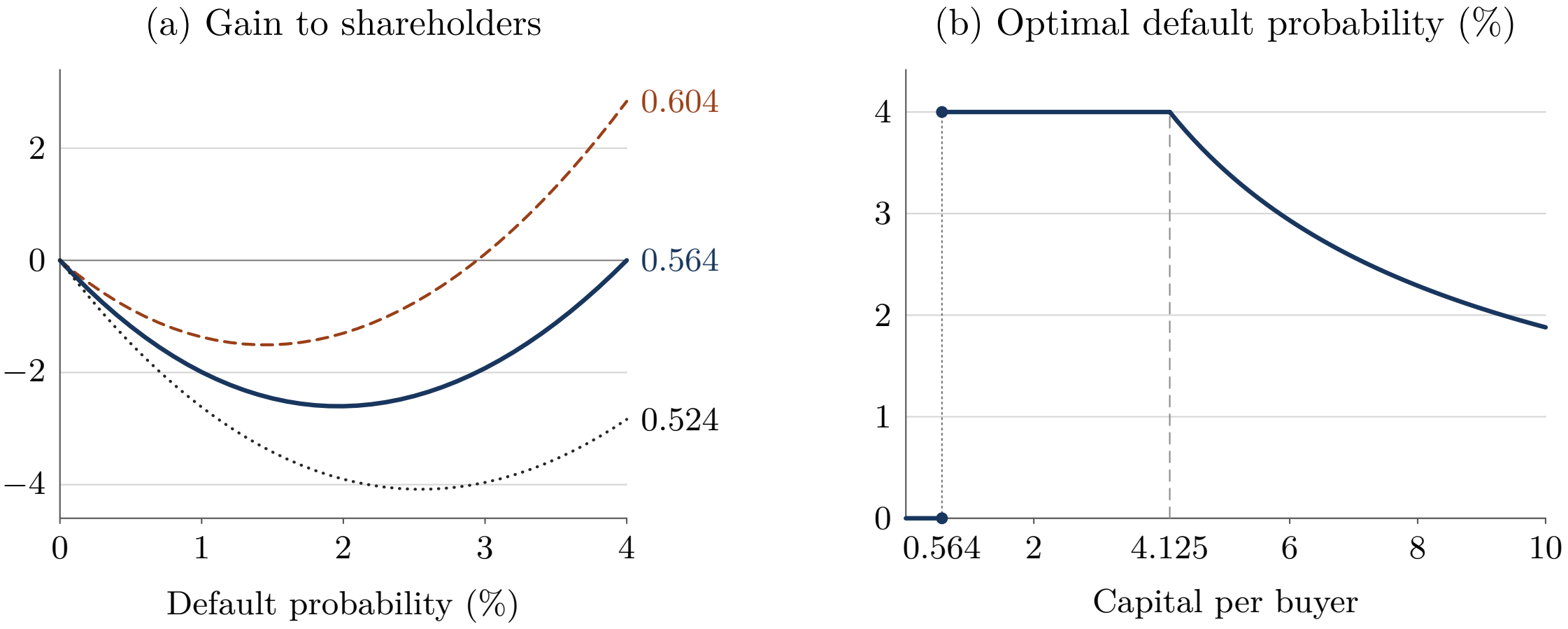

Figure~\ref{fig:switch} shows the choice. At the critical level of
capital, shareholders are indifferent between paying with certainty
and using the entire default allowance. Every intermediate portfolio
earns less. Just above that level, the firm shifts enough of its
reserves into the risky asset to more than offset the protection
provided by the new capital. Eventually it runs out of reserves to
shift. From then on, further capital makes the insurer safer.

Two forces determine where the switch occurs. To maintain a given
positive chance of default, the insurer must invest more than a
dollar in the risky asset for each extra dollar of capital. With limited liability and a positive expected
excess return, this makes an extra dollar worth more to shareholders
under the riskier policy. But default also changes what customers buy.
Premiums are proportional to expected payments. A buyer may ask for
a larger indemnity to make up for the risk of receiving nothing. We
show that the amount she expects to collect still falls. The insurer
therefore loses premium income whenever it takes more default risk.

Could an intermediate portfolio preserve enough business to beat
both extremes? The key is the margin on each promise, measured as the
premium less the amount due when the insurer pays.

Consider buyers for whom the two extreme portfolios tie at positive
capital before the budget binds. Theorem~\ref{th:switch} shows that
the switch is direct for every such population exactly when the
margin at the limit is nonpositive and a condition on returns holds.
If each extra promise is profitable, the firm may stop just short
of the limit. Even a small improvement in reliability can induce a large
increase in coverage.

Theorem~\ref{th:global} looks beyond the switch. When promised coverage
is decreasing and convex in the probability of default, it gives a
sharp test for when the whole decision reduces to comparing sure
payment with the largest default rate the firm can finance. Exponential
utility provides one application.

Two implications concern policyholders. Near the switch, a tighter
rule can induce the firm to pay with certainty even though the rule
allows some default. And if a small loss hits everyone at once, the
insurer may reach the default limit at a lower capital level.

\paragraph{Related literature.}
\citet{DS}, \citet{CM} and \citet{MW} study purchases and contract
form when insurers may fail to pay. We build on the deductible result
for total default to show how expected payments change with reliability.
\citet{BM} relate default to contracts, premiums and assets.
\citet{Boonen19} studies equilibrium recoveries. Under exact pooling,
\citet{Boonen26} derives deductibles with pro rata recovery and given
resources in each state. Here the insurer chooses its portfolio and
pays nothing in default.

\citet{RGW} and \citet{JW} study incentives to supply capital.
\citet{FKM} analyze investment and premiums with and without commitment.
We ask how a firm deploys capital already on its balance sheet when it
commits to a portfolio and buyers choose coverage at a fixed loading.
Capital can encourage risk taking in dynamic banking models
\citep{Blum,CR}. In insurance, \citet{GW} find that property and
casualty insurers shift toward safer corporate bonds after operating
losses. Our question is when the portfolio response reverses the
direct effect of capital on the probability of default.

Work on aggregate risk examines capital allocation \citep{SW}, the
benefits of pooling \citep{HA} and catastrophe insurance regulation
\citep{GL}. Our comparison isolates the effect of dependence by holding
capital and each buyer's loss distribution fixed.

\section{The contract and the portfolio}\label{sec:model}

The insurer has capital $A>0$ per buyer. At date zero it commits to
a portfolio. Buyers then choose their coverage and pay premiums. At
date one the insurer pays every promised indemnity if its assets
exceed total promises. Otherwise it pays nothing. Let $G$ denote the
event of payment and $r=\Prob(G^c)$ the default probability. Regulation
requires $r\le H$. In Figure~\ref{fig:switch}, $H=0.04$.

\subsection{What do buyers purchase at a given default probability?}

There is a unit mass of buyers. Each is too small to affect $G$.
A buyer with wealth $w$ and nonnegative loss $X$ can choose any Borel
indemnity schedule $f$ between zero and the loss. The insurer charges
a fixed multiple $k>1$ of the expected payment under the chosen
schedule. Thus the buyer solves
\begin{equation}\label{eq:buyer}
 \max_{0\le f(x)\le x}
 \E u\big(w-X-\pi+\ind_G f(X)\big),
 \qquad \pi=k\E[\ind_G f(X)] .
\end{equation}
Changing $f$ changes the buyer's own premium. She can always decline
insurance by setting $f=0$.

The risky asset has gross return $Z\ge0$ with finite mean $m>1$.
The safe asset pays one. The distribution function $F$ of $Z$ is
continuous and strictly increasing on $[0,1]$, with $0<H<F(1)$.
Private losses are independent of returns and pool exactly. That is,
for every measurable profile of schedules, total promised claims equal
the integral of buyers' expected indemnities almost surely
\citep{Sun}. This assumption covers nonlinear indemnities as well as
the losses themselves. Only $Z$ determines whether the insurer pays.
Section~\ref{sec:common} relaxes this last feature.

Utility is increasing, strictly concave and differentiable on an
interval containing all attainable wealths. Assume $\E X<\infty$ and
that $|u|$ and $u'$ are integrable at $w-X-k\E X$, a lower bound on
wealth. To give each buyer a reason to purchase some insurance, assume
\begin{equation}\label{eq:trade}
 \Prob\{X>0,\ u'(w-X)>k\E u'(w-X)\}>0 .
\end{equation}
At zero coverage, the marginal value of insuring these losses exceeds
the marginal cost of the premium.

Write $q(r)$ for total promised claims at optimal coverage. We allow
a single type of buyer or finitely many observable types with the same
$k$. In the latter case $q(r)$ averages their expected indemnities
using population weights.

\begin{lemma}[Promises and payments]\label{le:demand}
For each $0\le r<1$, the buyer chooses a deductible $d>0$ and receives
$(x-d)^+$ when the insurer pays, where $x^+=\max\{x,0\}$. The schedule
is unique up to events of probability zero. Expected payment
$(1-r)q(r)$ is positive, continuous and strictly decreasing in $r$.
Every buyer strictly prefers a lower default probability, taking the
change in premium into account.
\end{lemma}

To see the distinction, hold the premium fixed. A more reliable
insurer can deliver the same expected payment with a higher deductible,
concentrating coverage on larger losses. At the old optimum this raises
the marginal value of another dollar of expected payment
(Appendix~\ref{app:demand}). Buyers therefore spend more when payment
is more reliable. Their promised coverage may move in either direction.

\subsection{Which portfolio delivers that probability?}

The insurer collects $k(1-r)q(r)$ in premiums and promises $q(r)$.
Its \emph{margin} is
\[
 a(r)=[k(1-r)-1]q(r).
\]
This is the amount left from premiums after providing for every
promise. It can be negative even though the premium includes a loading
on expected payments.

Let $t$ be the amount invested in the risky asset. The balance earns
the safe return. Buyers choose coverage, which determines $q(r)$. The
insurer anticipates this response and maximizes expected equity,
\begin{equation}\label{eq:insurer}
 \begin{aligned}
 \max_{t,\,0\le r\le H}\quad &\E\big[(A+a(r)+t(Z-1))^+\big]\\
 \text{subject to}\quad
 &0\le t\le A+k(1-r)q(r),\\
 &r=\Prob\{A+a(r)+t(Z-1)\le0\}.
 \end{aligned}
\end{equation}
Limited liability gives shareholders the positive part of surplus.
The last line requires the portfolio to produce the default probability
that buyers used to choose coverage. If several prices are consistent
with a portfolio and buyer choices, we include all of them.

Consider a positive $r$. The surplus $A+a(r)$ must be positive,
since otherwise the insurer fails whenever $Z<1$. Default occurs when
the return falls below the cutoff $c(r)=F^{-1}(r)$. At that return
the loss on the risky asset just exhausts the surplus. Solving
$t[1-c(r)]=A+a(r)$ gives the investment and expected equity,
\begin{equation}\label{eq:inv}
 t=\frac{A+a(r)}{1-c(r)},\qquad
 J_A(r)=[A+a(r)]h(r),\qquad
 h(r)=\frac{\E[(Z-c(r))^+]}{1-c(r)} .
\end{equation}
For sure payment, set $c(0)=0$. Any $t\le A+a(0)$ is safe. The largest
such investment is uniquely best because $m>1$, so \eqref{eq:inv}
also holds at zero.

A positive default rate can become too expensive to maintain. An extra
dollar of capital requires $1/[1-c(r)]>1$ extra dollars in the risky
asset. Substituting into the budget in \eqref{eq:insurer} gives the
largest capital level consistent with that investment,
\begin{equation}\label{eq:budget}
 A\le C(r)=q(r)\left[\frac1{c(r)}-k(1-r)\right],
 \qquad C(0)=+\infty .
\end{equation}

\paragraph{Recovering the contract and portfolio.}
It remains to choose $r$ to maximize $J_A(r)$ over $[0,H]$ subject
to $A\le C(r)$ and $A+a(r)\ge0$. The set is compact by continuity
and $C(0+)=+\infty$. Points with zero surplus lose to sure payment.
For every maximizing rate, Lemma~\ref{le:demand} gives each deductible,
\eqref{eq:buyer} gives the premiums and \eqref{eq:inv} gives the
investment. The share invested in the risky asset is
$t/[A+k(1-r)q(r)]$. Conversely, every optimum arises this way.

\paragraph{The value of an extra dollar.}
At a fixed default rate, \eqref{eq:inv} makes expected equity a
straight line in capital. Its slope $h(r)$ starts at $h(0)=m$ and
increases strictly with $r$, since
\[
 h(r)-m=\frac{(m-1)c(r)+\E[(c(r)-Z)^+]}{1-c(r)} .
\]
For example, let $Z$ be uniform on $[0,3]$. To maintain four percent
default, the insurer must invest an extra $1/(1-0.12)\simeq1.14$
dollars in the risky asset for each additional dollar of capital.
An extra dollar of capital then adds about $1.57$ to expected equity,
compared with $1.50$ under sure payment.

\clearpage
\section{When does the insurer go straight to the limit?}\label{sec:switch}

Sure payment is feasible at every capital level. When does a riskier
portfolio become more attractive? Let $K(r)$ be the capital at which
rate $r>0$ gives the same expected equity as sure payment. Equating
the two values in \eqref{eq:inv} gives
\begin{equation}\label{eq:break}
 K(r)=\frac{m a(0)-h(r)a(r)}{h(r)-m}.
\end{equation}
Subtracting the two values at any capital level then gives
\begin{equation}\label{eq:gap}
 J_A(r)-J_A(0)=[h(r)-m][A-K(r)] .
\end{equation}
Suppose $K(H)<K(r)$ for every $0<r<H$ and the insurer can finance
$H$ at the tie. Then $H$ is the first rate to match sure payment.
Its equity line is the steepest, so it stays ahead while affordable.

\paragraph{What determines the ranking?}
Suppose the firm has one dollar left after reserving for claims.
It earns $m$ in expected equity under sure payment. At rate $r$ it
can earn the same amount with only $m/h(r)$ dollars. The fraction
$1-m/h(r)$ therefore measures how much surplus it can give up for
the investment advantage of default. Rewriting \eqref{eq:break} separates
this advantage from the change in business,
\begin{equation}\label{eq:factor}
 K(r)+a(0)=\phi(r)\,\frac{a(0)-a(r)}{r},
 \qquad \phi(r)=\frac{r}{1-m/h(r)} .
\end{equation}
The fraction multiplying $\phi(r)$ is the average loss of margin per
unit of default. Thus a low $\phi(r)$ means that shareholders can afford to give up
more margin per unit of default for the same initial surplus.

\begin{theorem}[A direct switch]\label{th:switch}
Fix the asset return distribution, the default limit $H$ and the
premium multiplier $k$. Consider all buyer populations in
Section~\ref{sec:model} for which the two extreme portfolios break even
at positive capital before the budget binds, so $0<A_*:=K(H)<C(H)$.
Suppose at least one such population exists.

The insurer switches directly from sure payment to the limit for every
such population if and only if
\begin{equation}\label{eq:direct}
 k(1-H)\le 1
 \qquad\text{and}\qquad
 \frac{\phi(H)}{1-H}\le\frac{\phi(r)}{1-r}
 \quad\text{for all }0<r<H.
\end{equation}
Under these conditions the complete set of optimal default rates is
\[
 \begin{cases}
 \{0\} & \text{if }0<A<A_*,\\
 \{0,H\} & \text{if }A=A_*,\\
 \{H\} & \text{if }A_*<A\le C(H).
 \end{cases}
\]
If either condition fails, a single type with smooth strictly concave
utility and a binary loss can make every optimum strictly interior at
$A_*$.
\end{theorem}

The first condition concerns the price of coverage. At the limit
the insurer receives at most one dollar in premiums per dollar
promised. The second concerns investment opportunities. It says that
the investment advantage per unit of \emph{default odds}, $r/(1-r)$,
is greatest at the limit, possibly with ties. Odds enter because
buyers pay for what they expect to collect. One dollar of expected
payment requires $1/(1-r)$ dollars of promises.

\newpage
\begin{proof}[Why the two conditions suffice]
Write $p(r)=(1-r)q(r)$ for expected payment. Substituting in
\eqref{eq:factor} gives
\begin{equation}\label{eq:weighted}
 K(r)+a(0)=\frac{\phi(r)}{1-r}\left[
 p(r)+(k-1)\frac{1-r}{r}\{p(0)-p(r)\}\right].
\end{equation}
By \eqref{eq:direct} the first factor is smallest at $H$.
The bracket is \emph{strictly} smallest there.

The weight $(k-1)(1-r)/r$ on $p(0)$ falls with $r$ and is at
most one at $H$. While it exceeds one the bracket exceeds
$p(0)$ because $p(0)>p(r)$. Once it falls to one or below, the bracket
is a weighted average. As $r$ rises, less weight falls on $p(0)$ and
the smaller payment $p(r)$ falls strictly by Lemma~\ref{le:demand}.

Thus $K(r)>K(H)$ for every intermediate rate. Equation~\eqref{eq:gap}
gives sure payment below $A_*$ and a tie with $H$ at $A_*$. Rate
$H$ is feasible at the tie and through $C(H)$. Over $A_*<A\le C(H)$
it earns strictly more than every other rate because its slope is greatest.
\end{proof}

For the converse, Appendix~\ref{app:sharp} constructs buyers whose
spending can fall sharply just before the default limit. When promises remain profitable at $H$, an intermediate rate
can preserve that business. When the return condition fails, even
nearly constant spending can favor an intermediate rate. The
construction also checks that the improvement can be financed.

\paragraph{A four percent limit.}
For a uniform return on $[0,3]$, $\phi(r)/(1-r)=(1-r)/(1+r)$ falls
strictly. At $H=1/25$ the price condition allows a loading of at
most $1/24$. At precisely that loading $a(H)=0$. The switch occurs
at $A_*=275q(0)/312$ before the budget binds precisely when expected
payment at the limit exceeds $3/26$ of its sure-payment level.

\subsection{A tighter rule can restore sure payment}

Just above the switch, shareholders gain little by moving to the
limit. Buyers experience the full change in payment risk.

\begin{proposition}[Tightening the standard]\label{pr:cost}
Under \eqref{eq:direct}, take a population in Theorem~\ref{th:switch}
and reduce the default limit from $H$ to a fixed $H'\in(0,H)$.
At $A=A_*+\eta$ for small $\eta>0$, shareholders lose a strictly
positive amount of expected equity, at most $\eta[h(H)-m]$.
Every buyer gains an amount of expected utility bounded away from
zero as $\eta\downarrow0$.

The insurer pays with certainty and the bound is exact if $k(1-H)<1$ or if
\begin{equation}\label{eq:sep}
 \inf_{0<r\le H'}\frac{\phi(r)}{1-r}>\frac{\phi(H)}{1-H}.
\end{equation}
\end{proposition}

\begin{proof}
The tighter rule excludes the unique optimum $H$. The new maximum
exists by compactness and must be lower. Sure payment remains feasible,
so shareholders lose at most the gap in \eqref{eq:gap} at $H$.
By Lemma~\ref{le:demand}, each buyer gains at least as much as she
would from a reduction in default from $H$ to $H'$. This gain is
strictly positive and independent of capital.

Under either extra condition $\inf_{0<r\le H'}K(r)>A_*$.
For \eqref{eq:sep} this follows from the first factor in
\eqref{eq:weighted}. If $k(1-H)<1$, the bracket at $H$ is strictly
below $p(0)$, whereas near zero it exceeds $p(0)$. Away from zero
the strict inequality is uniform by compactness. Equation~\eqref{eq:gap}
then gives sure payment for small $\eta$.
\end{proof}

\clearpage
\section{Global portfolio choice at every capital level}\label{sec:global}

The insurer in Figure~\ref{fig:switch} eventually invests its entire
budget. Beyond that point it cannot maintain a default probability of
four percent. Which rates should shareholders compare once the limit
is out of reach?

\paragraph{The two candidates.}
One is always sure payment. The other is the largest rate allowed by
both regulation and the investment budget,
\[
 r_B=\max\{0\le r\le H:A\le C(r)\}.
\]
This maximum exists and is positive because $C(0+)=+\infty$.
When $A\le C(H)$, it equals $H$. Otherwise it is the largest root
of $C(r)=A$ below $H$, where all funds are invested in the risky asset.
We call $r_B$ a candidate because it still needs positive surplus
$A+a(r_B)$ to be feasible.

\paragraph{A restriction on demand.}
We now allow any loading $k-1>0$ and assume that promised coverage
$q(r)$ is strictly decreasing and convex. As default risk rises,
buyers cut coverage, and the cuts per additional percentage point
become weakly smaller. The loss of margin in \eqref{eq:factor} has
two components,
\begin{equation}\label{eq:loss}
 \frac{a(0)-a(r)}{r}
   =kq(r)+(k-1)\frac{q(0)-q(r)}{r}.
\end{equation}
On promises that buyers keep, the insurer collects a lower premium.
On promises they drop, it loses the entire initial loading. The first
term falls strictly, the second weakly by convexity. Thus the average
loss of margin is strictly decreasing and exceeds $q(r)$.

\begin{theorem}[Global portfolio choice]\label{th:global}
Fix the return distribution and a maximum default limit
$0<\bar r<F(1)$. Consider the following decision rule.

\emph{Compare capital with $K(r_B)$.} Below it the insurer pays with
certainty. Above it the insurer chooses $r_B$. At equality exactly
these two rates are optimal.

This rule gives all optima for every $A>0$, every $k>1$, every
$0<H\le\bar r$ and every population in Section~\ref{sec:model} with
strictly decreasing convex $q$ if and only if
\begin{equation}\label{eq:test}
 \phi(x)\ge\min\left\{\phi(y),\
       x+\frac1{c(x)}-1,\ y+\frac1{c(y)}-1\right\}
       \qquad(0<x<y\le\bar r).
\end{equation}
If the test fails, an economy with exponential utility and two loss
levels can have both $0$ and $H$ feasible and every optimum strictly
between them.
\end{theorem}

A simple sufficient condition is that $\phi$ is nonincreasing. Then both factors in \eqref{eq:factor} favor the
larger rate. The extra terms in \eqref{eq:test} allow $\phi$ to rise
when the investment budget already rules out a profitable deviation.
If $\bar r<1-1/m$, a nonincreasing $\phi$ is also necessary.
Indeed $h(r)-m\ge(m-1)c(r)/(1-c(r))$ then gives
$\phi(r)<r+1/c(r)-1$ throughout the interval.

\paragraph{An example after the budget binds.}
At capital $A=6$ in Figure~\ref{fig:switch}(b), the four percent
limit is out of reach. Using the demand in Section~\ref{sec:example},
the budget equation $C(r)=6$ gives $r_B\simeq2.93\%$.
At that rate expected equity is $9.308$, compared with $9.040$
under sure payment. The theorem rules out all the rates in between.

\newpage
\begin{proof}[Why the comparison is global]
Suppose two positive rates $x<y$ satisfy the budget and $x$ does at
least as well as sure payment. We show that $y$ strictly improves on
$x$. Denote the left side of \eqref{eq:loss} by $\ell(r)$.
For $r=x,y$,
\[
 \begin{aligned}
 \phi(x)\ell(x)&\le A+a(0)=r\ell(r)+A+a(r)\\
 &\le r\ell(r)+[1/c(r)-1]q(r)\\
 &<[r+1/c(r)-1]\ell(x).
 \end{aligned}
\]
The inequalities use $A\ge K(x)$, the budget and
$q(r)<\ell(r)\le\ell(x)$, respectively. Both budget terms in
\eqref{eq:test} exceed $\phi(x)$, so $\phi(y)\le\phi(x)$.
Since $\ell(y)<\ell(x)$, \eqref{eq:factor} gives $K(y)<K(x)$.
The steeper line at $y$ therefore gives $J_A(y)>J_A(x)$.

Taking $y=r_B$ excludes every intermediate optimum. Whenever $r_B$
matches or beats sure payment its equity is positive, so its surplus
is positive as well. Equation~\eqref{eq:gap} now gives the rule.
Appendix~\ref{app:sharp} proves necessity.
\end{proof}

The demand restriction matters. Appendix~\ref{app:sharp} gives an asset
that passes the test in Theorem~\ref{th:global} but fails the one in
Theorem~\ref{th:switch}.

\subsection{Why default eventually falls}\label{sec:full}

Suppose $c(r)=b r^\beta$ on $[0,H]$, with $b>0$, $\beta\ge1$ and
$H<1/2$. This includes Figure~\ref{fig:switch}. Putting
$\theta=\beta/(1+\beta)$ and integrating gives
\[
 \E[(Z-c(r))^+]=m-c(r)+\theta r c(r),\qquad
 \phi(r)=\frac{r}{c(r)}\frac{\E[(Z-c(r))^+]}{m-1+\theta r}.
\]
Both factors are nonincreasing and the second decreases strictly.
Thus Theorem~\ref{th:global} applies. For $0<\beta<1$ both return
tests fail because $\phi(r)\to0$ as $r\downarrow0$.

\begin{corollary}[Capital and default]\label{co:cap}
Under these power quantiles and the demand restriction of
Theorem~\ref{th:global}, the insurer switches at most once from sure
payment to positive default as capital rises. If $0<K(H)\le C(H)$,
only $0$ is optimal below $K(H)$, both $0,H$ at $K(H)$ and only $H$
for $K(H)<A\le C(H)$. Above $C(H)$ the optimal risky portfolio uses
the entire budget. Its default rate solves $C(r)=A$ and falls to zero.
\end{corollary}

\begin{proof}
Since $(1-r)q(r)$ falls and $(1-r)c(r)$ rises,
$C(r)=(1-r)q(r)\{1/[(1-r)c(r)]-k\}$ decreases strictly wherever
positive. For $A>C(H)$ the unique root of $C(r)=A$ falls strictly
to zero as capital rises. At this root $t=q(r)/c(r)$, giving
\begin{equation}\label{eq:full}
 J_A(r)-J_A(0)=[mk(1-r)-1+\theta r]q(r)-m a(0).
\end{equation}
Sure payment earns more while the bracket is nonpositive. Once
positive, both the bracket and $q(r)$ rise with capital. The difference
then increases to $(m-1)q(0)>0$. For $C(H)>0$, the comparisons agree
at $C(H)$ and the sign below it is that of $A-K(H)$.
Otherwise \eqref{eq:full} alone applies. Either way the sign can
change at most once.
\end{proof}

\clearpage
\section{An application with exponential utility}\label{sec:example}

Take $u(w)=-e^{-\gamma w}$ with $\gamma>0$ and $Y=e^{\gamma X}$
integrable. Appendix~\ref{app:demand} proves that promises are decreasing
and convex and gives a quadratic alternative under a second moment
condition. The optimal deductible solves
\begin{equation}\label{eq:cara}
 y=k[\E Y-(1-r)\E(Y-y)^+],\qquad y=e^{\gamma d}.
\end{equation}
For Figure~\ref{fig:switch}, take a single type and a mean loss of one,
\begin{equation}\label{eq:example}
 X\sim\mathrm{Exp}(1),\qquad \gamma=\tfrac12,\qquad
 Z\sim\mathrm{Unif}[0,3],\qquad k=\tfrac{25}{24},\qquad H=\tfrac1{25}.
\end{equation}
Since $\E e^{\min(X,d)/2}=2-e^{-d/2}$, \eqref{eq:cara} yields
\begin{equation}\label{eq:explicit}
 q(r)=e^{-d(r)}=\big[k(1+\sqrt{1-(1-r)/k})\big]^{-2}.
\end{equation}
Hence $q(0)=16/25$ and $q(H)=9/16$. The switch occurs at
$A_*=22/39\simeq0.564$. The insurer maintains four percent default
until $C(H)=33/8=4.125$, then invests its entire budget and becomes
steadily safer by Corollary~\ref{co:cap}.

\begin{table}[!ht]
\centering
\caption{The two optimal policies at the switch}\label{tab:tie}
\small
\begin{tabular*}{\linewidth}{@{\extracolsep{\fill}}lrrrrrr@{}}
\toprule
Default & Deductible & Promises & Premium & Risky amount & Risky share & Equity\\
\midrule
$0\%$ & $0.4463$ & $0.6400$ & $0.6667$ & $0.5908$ & $48.0\%$ & $0.8862$\\
$4\%$ & $0.5754$ & $0.5625$ & $0.5625$ & $0.6410$ & $56.9\%$ & $0.8862$\\
\bottomrule
\end{tabular*}
\end{table}

Even as premiums fall, the risky share rises from 48 to 56.9 percent.
Buyers pay less but face a higher deductible and a risk of nonpayment.
Appendix~\ref{app:shock} verifies that both portfolios are strict local
optima and each offer has a unique price.

\paragraph{How much does contract choice matter?}
Hold the sure-payment schedule fixed and reprice it at each $r$.
By \eqref{eq:factor}, $K_{\rm fixed}(r)+a(0)=kq(0)\phi(r)$.
Since $\phi$ falls strictly, the insurer again switches directly
whenever the crossing is positive and affordable. Subtracting yields
\[
 K(H)-K_{\rm fixed}(H)=
 \frac{h(H)}{h(H)-m}\,[k(1-H)-1]\,[q(0)-q(H)] .
\]
At the benchmark the margin at $H$ is zero. The thresholds coincide.

At a 2 percent loading, smaller promises reduce losses at the limit
and bring the switch forward from $0.6537$ to $0.5998$. At 15 percent
they reduce profits and delay it from $0.3547$ to $0.4143$. All four
crossings precede full investment. At 15 percent Theorem~\ref{th:global}
gives a direct switch here, while Theorem~\ref{th:switch} shows that
different buyers can make an intermediate rate optimal at their tie.

\paragraph{What do buyers gain from a tighter rule?}
Just above the switch, at $A=A_*+\eta$, raising required reliability
from 96 to 99 percent induces sure payment. The certainty equivalent
cost $\pi+d-\gamma^{-1}\log k$ from \eqref{eq:cara} falls by
$\log(256/225)-5/48\simeq0.0249$, nearly 2.5 percent of the mean loss.
Shareholders give up $39\eta/550$ in expected equity.

\clearpage
\section{When losses arrive together}\label{sec:common}

Every buyer faces an extra loss of $z>0$ with probability one half.
Does it matter whether we toss a separate coin for each buyer or one
coin for everyone?

Take one type with loss $X+zS$, where $S$ equals zero or one with
equal probability and $X,S,Z$ are independent. With \emph{private}
shocks both components pool exactly. With a \emph{common} shock all
buyers share $S$ and $X$ pools conditional on it. Contracts depend
only on total loss. Each buyer faces the same loss distribution, but
now nonpayment can be more likely when she suffers the extra loss.

At $z=0$ suppose only $0$ and $H$ maximize equity at $A_*$.
Assume $J_{A_*}'(0)<0<J_{A_*}'(H)$, with derivatives taken from
inside $[0,H]$. Require positive surplus and budget slack at every
rate there, and the regularity conditions in Appendix~\ref{app:regular}.

\begin{proposition}[A common shock brings the switch forward]\label{pr:common}
For small $z>0$ each economy has a unique threshold near $A_*$.
The common economy reaches the default limit at strictly lower capital.

In this neighborhood only $H$ is optimal above each economy's threshold.
At the threshold $H$ ties with at least one safer rate. Below it the
private insurer pays with certainty. The common insurer can default
only in the high-loss state, with probability tending to zero as
$z\downarrow0$.
\end{proposition}

At the limit, the insurer can offset a rise in default in one state
with a decline in the other at no first-order cost. A safer insurer
must cut investment or accept some high-loss defaults. With $d_0$ the
original deductible under sure payment, Appendix~\ref{app:shock} gives
\begin{equation}\label{eq:wedge}
 A_{\rm private}(z)-A_{\rm common}(z)=
 \frac{z\,\Prob(X>d_0)}{2[h(H)-m]}
 \min\left\{m-1,\,
 \frac{-J_{A_*}'(0)}{c'(0)[A_*+a(0)]}\right\}+O(z^2).
\end{equation}
The two terms measure the costs of cutting investment and accepting
some default. The insurer chooses the cheaper response. The slope
difference $h(H)-m$ converts the equity loss into capital.

For the insurer in Figure~\ref{fig:switch}, the thresholds are
\begin{equation}\label{eq:expansion}
 A_{\rm private}(z)=\frac{22}{39}+\frac{55}{312}z^2+O(z^4),
 \qquad
 A_{\rm common}(z)=\frac{22}{39}-\frac{979}{1404}z+O(z^2).
\end{equation}
At capital $22/39$, the insurer pays with certainty under private
shocks and defaults four percent of the time under a common shock. The buyer's extra
certainty equivalent cost approaches 2.5 percent of mean loss.
In general, between the thresholds the utility loss tends to the
positive gap in Lemma~\ref{le:demand} as the interval shrinks to zero.

\section{Conclusion}

At a fixed investment, capital protects policyholders. When the insurer
can reinvest, the return to risk and the value of the business it stands
to lose determine whether it moves straight to the default limit.
Near the switch, tighter regulation can restore sure payment at little
cost to shareholders. This comparison holds capital and the loading
fixed. It leaves open the effects of costly new equity and partial
recovery in default.

\clearpage
\linespread{.99}\selectfont
\setlength{\abovedisplayskip}{6pt plus 2pt minus 2pt}
\setlength{\belowdisplayskip}{6pt plus 2pt minus 2pt}
\setlength{\belowdisplayshortskip}{4pt plus 1pt minus 1pt}
\appendix
\numberwithin{equation}{section}
\section{Insurance demand}\label{app:demand}

\begin{proof}[Proof of Lemma~\ref{le:demand}]
Fix a buyer and write $s=1-r$ for the probability of payment.

\emph{Optimal coverage at a fixed premium.}
For an expected payment $p\in[0,s\E X]$, choose $d$ with
$s\E(X-d)^+=p$. The premium is $kp$. Compare $(X-d)^+$ with any
schedule at that price. In payment states the change in coverage has
mean zero. Below $d$ it can only be positive or zero, and marginal
utility there is no higher than the constant marginal utility above
$d$. Concavity therefore bounds the utility gain by zero. In default
wealth is unchanged.

\emph{Existence and uniqueness.}
Allow $d=\infty$ for zero coverage. The extended interval is compact. Dominated convergence gives joint continuity in $(d,s)$.
Utility is strictly concave in schedules up to loss-null sets. Indeed,
identical final wealth would require the paid deviation to equal its
premium change almost surely. Taking expectations gives a zero change
since $k>1$, and independence gives identical schedules. Thus the
optimal payment is unique and continuous in $s$. A bounded positive
deviation from zero on the strict event in \eqref{eq:trade} proves positive
demand. Full coverage is suboptimal. At that schedule the marginal
utility in paying states is its lowest possible value at the prevailing
price, strictly below $k$ times mean marginal utility. A small bounded reduction of
positive coverage therefore improves utility. In particular $0<d<\infty$.

\emph{Marginal value of spending.}
Mixing schedules shows that optimized utility is concave in $p$.
Let $b(x)=u'(w-kp-x)$ and $D(d)=\E[b(X)-b(X\wedge d)]$.
At an interior $p$ the derivative of optimized utility is
\begin{equation}\label{eq:der}
 b(d)-k\{\E b(X)-sD(d)\}.
\end{equation}
The price term follows by dominated differentiation. Holding price
fixed, two nearby deductibles change coverage only above the smaller
one. The utility increment per expected dollar lies between the two
marginal utilities at the deductibles. The map $d\mapsto\E(X-d)^+$ is continuous and strictly decreasing
while positive. Its continuous inverse gives the derivative even at
loss atoms.

\emph{More reliable payment.}
Hold $p$ at the optimum for $s_1$. Increasing reliability to
$s_2>s_1$ raises the deductible from $d_1$ to $d_2$.
The first-order condition \eqref{eq:der} at $s_1$ implies
$ks_1\Prob(X>d_1)\le1$ since the corresponding states alone contribute
$s_1\Prob(X>d_1)b(d_1)$ to mean marginal utility. Moreover
\[
 D(d_1)-D(d_2)\le\Prob(X>d_1)[b(d_2)-b(d_1)].
\]
Hence the increase in \eqref{eq:der} is at least
\[
 [1-ks_1\Prob(X>d_1)][b(d_2)-b(d_1)]+k(s_2-s_1)D(d_2)>0.
\]
The strict sign follows from positive payment and strict concavity.
The optimum at $s_2$ must exceed $p$.

\emph{Buyer welfare.}
At $s_2$ buy $s_1/s_2$ times the old schedule for the same premium.
To replicate the old lottery, cancel each successful payment independently
with probability $1-s_1/s_2$ after drawing the new payment event,
using the original schedule. The scaled payment equals the conditional
mean of this lottery given the loss and the new event. Strict concavity
gives a strict gain even before reoptimization.
\end{proof}

\paragraph{Exponential utility.}
Continue to write $s=1-r$. Canceling the wealth and premium factors
in \eqref{eq:der} at the optimum gives \eqref{eq:cara}. Put $M=\E Y$. The right side of \eqref{eq:cara}
minus $y$ is concave, positive at $1$ and negative at $kM$ by
\eqref{eq:trade}. Its unique root is obtained by iterating
\[
 z_0(s)=0,\qquad z_{n+1}(s)=ks\,\E[(Y-kM+z_n(s))^+].
\]
Indeed the iterates rise in $n$ and are bounded by $kM-1$, since the
map sends that bound to $ks(M-1)<kM-1$. The limit is $kM-y$.
Each iterate is nonnegative, nondecreasing and convex in $s$.
Taking positive parts preserves these properties, as does multiplication
by $s$ for such functions. The limit is strictly increasing by the
fixed point equation and $\Prob(Y>kM)>0$. Consequently $y$ is concave
and strictly increasing in $r$, as is $d=\gamma^{-1}\log y$.
Taking the positive part of $X-d$ and integrating gives convexity of
$q$, with strict decrease from the same upper tail. This argument
also applies type by type.

\paragraph{Quadratic utility.}
Alternatively take $u'(w-y)=b+y$ for $y\ge0$, $b>0$,
$1<k<2$, $\E X^2<\infty$ and \eqref{eq:trade}. Set
$d_0=(k-1)b+k\E X$ and $\rho=k(2-k)\in(0,1)$ in this paragraph.
Mean marginal utility is $b+\E X+(k-1)sq$. Thus \eqref{eq:der} gives
$d=d_0-\rho s q$ and
\[
 q=\E[(X-d_0+\rho s q)^+]
   =\sup_{0\le g(X)\le1}\frac{\big(\E[g(X)(X-d_0)]\big)^+}
                                      {1-\rho s\E g(X)} .
\]
For each weight, move the term in $q$ to the left of the inequality
obtained by replacing the positive part by the weighted argument.
The positive-part indicator attains equality. The ratios are convex
and nonincreasing in $r$, and the attaining weight at the larger rate
has positive mass and numerator. This proves strict decrease and
convexity without an exponential moment.

\section{Sharpness and extensions}\label{app:sharp}

\subsection{Why both conditions in Theorem~\ref{th:switch} are needed}
Write $p(r)=(1-r)q(r)$. We construct buyers who change their
spending very little up to a chosen rate, then cut it sharply. Fix $0<x<H$ and $R>1$. For small $U>0$ and $L=U/R$, a
single type with a binary loss can make $(p(0),p(x),p(H))$ arbitrarily
close to $(U,U,L)$, even for $x$ close to $H$.

Let wealth be zero and the loss be one with probability $b\in(0,1/k)$
and zero otherwise. Take $U<b(1-H)$. Choose $B$ so that
$D=(1-kb)B-k(1-b)>0$, and choose $M>B$ so that
$D=kb(M-B)(x+H)/2$. With $s_n(y)=(1+e^{-ny})^{-1}$, set
\[
 u_n'(-y)=1+(B-1)s_n(y-kU)+(M-B)s_n(y-1-kL).
\]
Marginal utility thus rises in cost $y$ from $1$ to $B$ and then
to $M$, with smooth transitions. Utility is increasing and strictly
concave, and $D>0$ gives
\eqref{eq:trade} for large $n$. For payment $p$ the indemnity at one
is $p/[b(1-r)]$. Differentiating expected utility in $p$ gives
\begin{align*}
 &[1-kb(1-r)]u_n'\left(-kp-1+\frac{p}{b(1-r)}\right)\\
 &\hspace{30mm}{}-k(1-b)u_n'(-kp)-kbr u_n'(-kp-1).
\end{align*}
For $p$ near $[L,U]$ the paid loss has wealth cost
$1+kp-p/[b(1-r)]$ strictly between $kU$ and $1$, since $kb<1$
and $U<b(1-H)$. The other costs are $kp$ and $1+kp$.
The limiting derivative at each fixed $p$ near this interval is
\[
 \begin{cases}
 D &\text{just below }L,\\
 D-kbr(M-B) &\text{between }L\text{ and }U,\\
 (1-k)B-kbr(M-B)&\text{just above }U .
 \end{cases}
\]
The middle expression is positive at $r=0,x$ and negative at $r=H$.
Thus, for $r=0,x$ the derivative changes sign arbitrarily close to
$U$ as $n$ grows. At $H$ it does so near $L$. This proves the claim.

\paragraph{When is the class nonempty?}
Normalize by $p(H)$. By \eqref{eq:break}, $K(H)/p(H)$ is affine and
strictly increasing in $R=p(0)/p(H)>1$, with value
$\phi(H)/(1-H)-(k-1)$ at one. The budget bound $C(H)/p(H)$ equals
$1/[(1-H)c(H)]-k$. It must be positive and exceed that starting
value. Equivalently $k(1-H)c(H)<1$ and $\phi(H)<H+1/c(H)-1$. Conversely they allow a ratio with $0<K(H)<C(H)$,
which persists in the approximation above.

\paragraph{When can an intermediate rate improve on the tie?}
Suppose first that $k(1-H)>1$. Choose any such ratio. At the target
payments, as $x\uparrow H$ the advantage of $x$
over $H$ at $A=K(H)$ tends to
$h(H)[k-1/(1-H)](U-L)>0$.
If $k(1-H)\le1$ but the return inequality fails at $x$, take $R$
close to one. At one, $0<K(H)<C(H)$ and
\eqref{eq:weighted} gives $K(x)<K(H)$. All inequalities persist
for $R>1$ sufficiently close to one. In either case first fix $x,R$
giving strict inequalities and then take $n$ large. Set $A=K(H)$
for the resulting population.

\paragraph{Can the improvement be financed?}
If affordable, $x$ beats both endpoints and has positive value.
Otherwise $C(0+)=+\infty$ and continuity give $0<y<x$ with $C(y)=A$.
At $y$ full investment gives positive pre-investment surplus and
\[
 J_A(y)=[A+kp(y)]\E[(Z-c(y))^+]
       > [A+kp(H)]\E[(Z-c(H))^+]\ge J_A(H).
\]
The first inequality uses Lemma~\ref{le:demand} and the strict fall
in the expected excess above the cutoff. Thus an implementable policy
beats both endpoints in either case. Existence gives the conclusion.
\hfill$\square$

\subsection{Why the return test in Theorem~\ref{th:global} is necessary}
Suppose \eqref{eq:test} fails at $x<y$. Choose a number $b$ with
\[
 \phi(x)<b<\min\{\phi(y),\,x+1/c(x)-1,\,y+1/c(y)-1\}.
\]
We may assume $y<b$. Indeed $x<\phi(x)<b$. If $b\le y$, both
$\phi(b)$ and $b+1/c(b)-1$ exceed $b$. Move $y$ to a point just
below $b$ by continuity.

Set $H=y$. Let $X$ be a unit loss with probability $\epsilon$ and
zero otherwise, use utility $-\exp(-w)$, and take $k=1+\epsilon$,
$A=b\epsilon$. Condition~\eqref{eq:trade} holds for small $\epsilon$.
The root in \eqref{eq:cara} is between $1$ and $k\E e^X\to1$,
so $q(r)/\epsilon\to1$ at $r=0,x,y$. These demands are strictly
decreasing and convex by Appendix~\ref{app:demand}. For $r=x,y$,
\[
 \frac{A+a(r)}{\epsilon}\longrightarrow b-r>0,\qquad
 \frac{K(r)}{\epsilon}\longrightarrow\phi(r).
\]
The first limit lies strictly below $1/c(r)-1$, so both rates pass
the budget test for sufficiently small $\epsilon$. By \eqref{eq:gap}
we have $J_A(x)>J_A(0)>J_A(y)$. This proves necessity.\hfill$\square$

\paragraph{An asset that separates the two tests.}
Take $m=2$
and $c(r)=3r/4$ up to $H=1/25$, continuing the quantile linearly
to achieve the stated mean. Then
$\phi(r)=(2-3r/4+3r^2/8)/[(3/4)(1+r/2)]$ decreases, but
$\phi(r)/(1-r)$ is strictly larger at $H$ than at $H/2$.
Theorem~\ref{th:global} applies to convex decreasing demand.
By Theorem~\ref{th:switch} another population with
the same asset and $k=25/24$ can make an interior policy strictly
better for shareholders at the tie.

\subsection{Two further implications}

\paragraph{An improvement in good returns.}
Under Proposition~\ref{pr:cost}, keep capital at
$A_*$ and raise mean returns by $\eta$ by improving only returns above
one, preserving our assumptions. Payment events stay fixed, so equity
rises by $\eta t$. At the tie the policy at $H$ invests strictly more than
any other feasible rate because equity equals $t\E[(Z-c(r))^+]$.
Under either extra condition in that proposition sure payment wins under $H'$ for small
$\eta$. Indeed $a(r)<a(0)$ by \eqref{eq:weighted}, so the extra
investment over sure payment is at most
$[A_*+a(0)][h(r)-m]/(m-1)$ by \eqref{eq:inv}. The uniform gap in
break-even capital therefore suffices here too.

\paragraph{Full investment without convexity.}
If $C$ is strictly decreasing on its positive range, $C(H)>0$ and
$J_{C(H)}$ is nondecreasing on $[0,H]$, then
$J_A(r)=J_{C(H)}(r)+[A-C(H)]h(r)$ rises strictly in $r$ for $A>C(H)$.
The unique winner is again the full-investment rate.

\section{Common shocks and the examples}\label{app:shock}
\subsection{Conditions and proof of Proposition~\ref{pr:common}}\label{app:regular}

\paragraph{Regularity conditions.}
In addition to the conditions in Section~\ref{sec:common}, assume
$2H<F(1)$ and a twice continuously differentiable $c$ with positive
derivative on $[0,2H]$.
For every pair of conditional default probabilities averaging at most
$H$, assume the optimal deductible, conditional mean promises and premium
admit twice continuously differentiable extensions in the probabilities
and $z$ near zero. Assume no atom at the sure-payment deductible $d_0$
and the integrability condition of Section~\ref{sec:model} up to losses
$X+\bar z$ for some $\bar z>0$.

\paragraph{Buyer optimality.}
Write $r_0=r-v$ and $r_1=r+v$ for conditional default rates,
so $v$ is half the gap. Initially $|v|\le r\le H$. Put $X_j=X+jz$, $Q_j=\E[(X_j-d)^+]$
and $\pi=\frac{k}{2}\sum_{j=0}^1(1-r_j)Q_j$. With initial wealth
$w$, the buyer equation is
\begin{equation}\label{eq:shock}
 u'(w-\pi-d)=\frac{k}{2}\sum_{j=0}^1\E\!\left[
 r_j u'(w-\pi-X_j)+(1-r_j)u'(w-\pi-(X_j\wedge d))\right].
\end{equation}
At $z=0$ it reduces to \eqref{eq:der} set equal to zero. A sufficient
smoothness test is that both $Q_j$ and the difference of the two sides
of \eqref{eq:shock} extend twice continuously differentiably near the
pooled solutions in all arguments, with nonzero derivative of this
difference in $d$. The implicit function theorem and compactness give
a uniform neighborhood. Deductibles stay positive by Lemma~\ref{le:demand}.

By concavity and \eqref{eq:shock}, the gain from any deviation is
bounded above by the expectation of its paid change in coverage times
$u'(w-\pi-(X_j\wedge d))-u'(w-\pi-d)$. This multiplier vanishes above $d$ and is
nonpositive below, where coverage can only rise. Uniqueness follows
as in Lemma~\ref{le:demand}, since each state pays with positive
probability. This argument permits arbitrary schedules on total loss
even when the conditional loss supports overlap.

\paragraph{Which default rates can be sustained?}
Let $D_j=A+\pi-Q_j$ and $\Delta=Q_1-Q_0$. For small $z>0$,
$\Delta>0$ uniformly by positive coverage, so consistency implies
$v\ge0$. The margins $D_j$ stay positive. If both states can
default, their cutoffs give
$t=D_0/[1-c(r-v)]=D_1/[1-c(r+v)]$. Equivalently
\begin{equation}\label{eq:split}
 c(r+v)-c(r-v)-
 \frac{\Delta}{D_0}[1-c(r-v)]=0 .
\end{equation}
If only state one defaults, $v=r$, $t=D_1/[1-c(2r)]\le D_0$.
The inequality says that the left side of \eqref{eq:split} at $v=r$
is nonpositive. At zero take the best sure investment $D_1$.

At $z=0$ the derivative of the left side in $v$ is
$c'(r+v)+c'(r-v)$, uniformly positive. On the diagonal $v=r$
the derivative along the diagonal is $2c'(2r)>0$. These signs persist.
For $z>0$ the expression is negative at $v=0$, and positive on the
diagonal at $H$. Hence it vanishes on the diagonal at exactly one
$r_J$. For $r\le r_J$ the solution is $v=r$. For $r\ge r_J$
it is the unique root of \eqref{eq:split}, smooth by the implicit
function theorem and uniformly $O(z)$. The two branches agree at the junction. With
$D_*=A_*+a(0)$, differentiation on the diagonal gives
\begin{equation}\label{eq:jun}
 \partial_z r_J(A_*,0)=\frac{\Prob(X>d_0)}{2c'(0)D_*}.
\end{equation}
Indeed $\Delta_z=\Prob(X>d_0)$ there because the deductible change
cancels. Thus $r_J=O(z)$. All the indicated amounts are affordable
by uniform slack at the baseline, continuity on the upper branch and
convergence to the best sure amount on the shrinking lower branch.

\paragraph{Equity.}
Put $L(r)=\E[(Z-c(r))^+]$, so $L'(r)=-(1-r)c'(r)$.
Write $J_1$ for equity when only the high-loss state can default
and $J_2$ for equity when both states can default. Integrating
over returns gives
\begin{align}
 J_1(r)&=\tfrac12[D_0+(m-1)t+t L(2r)],
 & t&=D_1/[1-c(2r)],\label{eq:low}\\
 J_2(r)&=\tfrac12 t[L(r-v)+L(r+v)],
 &t&=\frac{D_0+D_1}{2-c(r-v)-c(r+v)} .\label{eq:high}
\end{align}
Let $J_P$ denote equity in the private economy. It has $v=0$
and aggregate promise $(Q_0+Q_1)/2$. At fixed $r$ on the upper branch,
$J_2(r)=J_P(r)+O(z^2)$ uniformly. To see this, the difference in
deductibles from setting $v=0$ is $O(z|v|)$ since at $z=0$ the
response is independent of $v$. The same is true of the premium
and average promise. The symmetric sums of $L$ and $c$ differ from
twice their central values by $O(v^2)$.

\paragraph{Global comparison.}
Both the upper and private values reduce to $J_{A_*}$ at the baseline.
By smoothness their derivative signs persist near zero and $H$.
On the remaining compact interval a strict uniform gap persists.
Hence only $0,H$ can win in the private economy, and only
$[0,r_J]$ and $H$ in the common economy.

To compare $H$ with the whole interval $[0,r_J]$, fix
$0\le\lambda\le1$ and consider $J_2(H)-J_1(\lambda r_J)$. The derivative in $A$
of this difference at the baseline is $h(H)-m>0$ for every $\lambda$,
since $r_J(A,0)=0$ identically. The derivative remains uniformly
positive. The minimum of the equity differences over $\lambda$ therefore
increases strictly in capital. It crosses zero exactly once near $A_*$
by continuity and opposite signs at the ends of a small capital interval.
The private gap has the same positive slope at the tie. Both crossings
are $O(z)$ from $A_*$ by the uniform slope bound and smoothness.

\paragraph{The size of the shift.}
At zero default the common insurer gives up $(m-1)\Delta/2$ relative
to the private insurer. At the other end of the short interval,
$J_1(r_J)=J_2(r_J)=J_P(r_J)+O(z^2)$. Using \eqref{eq:jun}, the
two losses relative to $J_P(0)$, for $A=A_*+O(z)$, are
\[
 \frac{z}{2}\Prob(X>d_0)(m-1)+O(z^2),\qquad
 -J_{A_*}'(0)\frac{z\,\Prob(X>d_0)}{2c'(0)D_*}+O(z^2).
\]
Linear interpolation bounds the gain over the better endpoint by
$O(z^2)$, since \eqref{eq:low} has bounded second derivative and the
interval has length $O(z)$. This also covers equal first-order losses.
The derivative of the safer branch at the baseline is
$J_{A_*}'(0)+(m-1)c'(0)D_*$ by \eqref{eq:low}. By continuity, a positive sign makes $r_J$ uniquely best on that
branch, and a negative sign makes zero uniquely best. When the
derivative vanishes, uniqueness on this branch is unnecessary.
At $H$ the two economies differ only by $O(z^2)$. Dividing the smaller
loss by the private gap slope $h(H)-m+O(z)$ proves \eqref{eq:wedge}.
The welfare limit follows by continuity and Lemma~\ref{le:demand}.
\hfill$\square$

\subsection{Exponential utility}

\paragraph{Prices in Table~\ref{tab:tie}.}
Each offer has a unique price. For either row,
fix $q$ and the risky share $\alpha$. A payment probability $x$ must
satisfy
\[
 x=\min\left\{1,\ \frac23+\frac{1-q/(A+kxq)}{3\alpha}\right\}.
\]
The right side is concave, positive at zero for both rows and at most
one. Its difference from $x$ has exactly one zero, since the secant
slope from zero to the first root is negative.

\paragraph{Verification of \eqref{eq:expansion}.}
For the parameters in \eqref{eq:example} set $b=e^{z/2}$,
$M=(1+b)/2$ and $N=(1+b^2)/2$. For $d>z$ the promises are
$Q_j=b^{2j}e^{-d}$ and the capped moment in state $j$ is
$2b^j-b^{2j}e^{-d/2}$. Equation~\eqref{eq:shock} gives
\[
 e^{d/2}=k\left[M+
 \sqrt{M^2-\frac{(1-r)N-(b^2-1)v/2}{k}}\right].
\]
The discriminant is uniformly positive at zero and $d\ge-\log(16/25)$
there. This verifies smoothness and $d>z$ locally. The baseline has
$A_*+a(r)\ge A_*$ and $C(r)\ge33/8$ for $0<r\le H$.
Differentiating \eqref{eq:explicit} gives
$q'(0)=-64/25$ and $q'(H)=-675/448$, which by \eqref{eq:inv} give
$J_{A_*}'(0)=-89/325$ and $J_{A_*}'(H)=291/1144$.

In the private economy put $x=N/M^2=1+\tanh^2(z/4)$.
The threshold is $275/312$ times the sure-payment promise
$x/[k^2(1+\sqrt{1-x/k})^2]$. Its logarithmic derivative in $x$
at one is $5$, giving the stated quadratic term. In \eqref{eq:wedge},
$\Prob(X>d_0)=16/25$, $D_*=192/325$, $c'(0)=3$ and
$h(H)-m=39/550$. The second term in the minimum is smaller, so the
linear coefficient of the threshold gap is $979/1404$ and the safer
common rate is $r_J>0$ for small $z$.

\subsection{Log utility}
Keep the returns, price multiplier and standard in \eqref{eq:example}.
Take $w=2$, $u(w)=\log w$ and let $X$ equal zero or one with equal
probabilities. Wealth is positive even under the largest possible premium
and loss for small $z$. At $z=0$ let $g=k(1-r)$. The indemnity at one
is $2q$. Differentiating utility in $q$ and dividing by $(1-r)/2$ gives
\[
 f(q,r)=\frac{2-g}{1+(2-g)q}-\frac{k}{2-gq}-\frac{kr}{1-gq}=0.
\]
On $0.38\le q\le0.45$, $0\le r\le H$, direct bounds give
$f_q<-0.8$ and $-2<f_r<0$.
Indeed for $b=1+(2-g)q$, $a=2-gq$, $e=1-gq$,
\[
 -f_q=(2-g)^2/b^2+kg/a^2+krg/e^2,\qquad
 f_r=k/b^2+k^2q/a^2-k/e+k^2rq/e^2 .
\]
Use $1.36<b\le1.45$, $1.53<a\le1.62$, $0.53<e\le0.62$.
The signs $f(0.38,H)>0>f(0.45,0)$ place the root in the box.
Thus $d=1-2q$ stays away from both atoms and the smoothness test
for \eqref{eq:shock} holds. We find $q(0)=252/575$ and
$A_*=231/598$ by Theorem~\ref{th:switch}. All rates have
strict budget slack since $C(H)=(22/3)q(H)>2.78$ and $C$ decreases.
Here $q'(0)=-435708/330625$, so $J_{A_*}'(0)=-689094/4298125$.
At $H$ the derivative is positive since
$A_* h'(H)/h(H)>0.45k$.

With private increments, the sure-payment promise $q$ satisfies
\[
 \frac{2-k}{1-z/2+(2-k)q}
  =\frac{k}{2}\left(\frac1{2-kq}+\frac1{2-z-kq}\right)
\]
by \eqref{eq:shock}. Its derivative at zero is $12/575$.
Hence $A_{\rm private}'(0)=11/598$. In \eqref{eq:wedge} use
$\Prob(X>d_0)=1/2$ and $D_*=3024/7475$. The resulting common
threshold derivative is $-19261/43056$.

\clearpage
\linespread{1.058}\selectfont
\section*{Data and code}
The paper uses no external data. The accompanying script \texttt{checks.py}
reproduces Figure~\ref{fig:switch} and Table~\ref{tab:tie} and checks the
examples in Appendix~\ref{app:shock} from the conditional payment equations.

\section*{Declaration of generative AI use}
GPT-6.3 Astra was used to develop and check mathematical arguments, search
the literature, draft and revise the manuscript, and write the code
for numerical calculations and figures.

\end{document}